\documentclass[pdflatex,sn-mathphys-num]{sn-jnl}

\usepackage{graphicx}%
\usepackage{amsmath,amssymb,amsfonts}%
\usepackage{amsthm}%
\usepackage[title]{appendix}%
\usepackage{xcolor}%
\usepackage{array}%
\usepackage{booktabs}%
\graphicspath{{figures/}}

\theoremstyle{thmstyleone}%
\newtheorem{theorem}{Theorem}%
\newtheorem{corollary}[theorem]{Corollary}%
\newtheorem{proposition}[theorem]{Proposition}%
\theoremstyle{thmstyletwo}%
\newtheorem{example}[theorem]{Example}%
\newtheorem{remark}[theorem]{Remark}%
\theoremstyle{thmstylethree}%

\newcommand{\ket}[1]{|#1\rangle}
\newcommand{\bra}[1]{\langle #1|}
\newcommand{\braket}[2]{\langle #1|#2\rangle}
\newcommand{\ketbra}[2]{|#1\rangle\langle #2|}
\newcommand{\Tr}{\operatorname{Tr}}
\newcommand{\diag}{\operatorname{diag}}
\newcommand{\EE}{\mathbb{E}}
\newcommand{\ZZ}{\mathbb{Z}}
\newcommand{\CC}{\mathbb{C}}
\newcommand{\one}{\mathbf{1}}
\newcommand{\norm}[1]{\|#1\|}
\newcommand{\abs}[1]{|#1|}
\newcommand{\Deph}{\mathcal{D}}
\newcommand{\Cov}{\mathcal{H}}
\newcommand{\CW}{\mathcal{C}}
\newcommand{\DD}{\Delta_{\Deph}}
\newcommand{\esym}{e^{\Deph}}

\begin{document}

\title[Symmetry without inverses]{Symmetry without inverses: sharing a quantum weight in equivariant quantum neural networks}

\author*[1,2]{\fnm{Quoc Chuong} \sur{Nguyen}}\email{nguyenquocchuong2@duytan.edu.vn}

\affil*[1]{\orgdiv{Institute of Fundamental and Applied Sciences}, \orgname{Duy Tan University}, \orgaddress{\city{Ho Chi Minh City}, \postcode{700000}, \country{Vietnam}}}

\affil[2]{\orgdiv{Faculty of Natural Sciences}, \orgname{Duy Tan University}, \orgaddress{\city{Da Nang}, \postcode{550000}, \country{Vietnam}}}

\abstract{Weight sharing and equivariance organize many neural networks: one set of parameters is reused at many places, and each layer commutes with a symmetry of the task. We study both principles when the shared weight is a quantum state available in a single copy and the symmetry is dephasing, which has no inverse. First, reuse makes a quantum weight classical: for devices with arbitrary quantum memory that receive their inputs one after the other, the best error over many uses converges to the distance from layers that measure the weight once and keep only the outcome. For symmetries given by compact groups, respecting the symmetry adds no cost at any number of uses. Dephasing behaves differently. We construct layers, one for every odd prime $p$, that can be shared without error at every use, whereas every device that respects dephasing covariance at each use, jointly with the rest of the device, has an average error of at least $1-\beta_p-1/\sqrt n$ after $n$ uses, where $\beta_p\to0$. This bound is positive after a few uses and also holds for the worst-case error. The obstruction is that averaging, which makes group symmetries free, fails for dephasing: the best average that keeps populations and damps all coherences equally retains a fraction $1/(d-1)$ of them. The lost part lies entirely in coherences of the output. The principal quantitative bounds and the main separation statements are formally verified in the proof assistant Lean.}


\maketitle

\section{Introduction}

Much of the success of deep learning rests on two simple design principles. The first is \emph{weight sharing}: a convolutional network applies the same filter at every position of an image, and a recurrent network applies the same update at every time step. The second is \emph{equivariance}: a layer is constrained to commute with a symmetry of the problem, so that, for example, shifting the input shifts the output in the same way. Both principles reduce the number of free parameters and encode prior knowledge about the task, and both have been carried over to quantum neural networks~\cite{cong2019,bausch2020,meyer2023,nguyen2024}. In that setting the weights are usually classical numbers, such as the angles of parameterized gates, and the symmetries are groups.

Both assumptions are convenient, and both can fail. In this paper we study the two principles in a regime where neither holds.

First, the weight may itself be quantum. A quantum layer can be \emph{programmed} by a quantum state $q$ that interacts with the data~\cite{nielsen1997}. Such a weight cannot be copied~\cite{barnum1996}, so if only one copy of $q$ is available, every use of the layer has to draw on the same physical system. This situation arises whenever the weight is supplied by another party, is the output of a process that is not known to the user, or is itself quantum data held in memory, such as a quantum training set~\cite{monras2017}. A weight that can be prepared again from a known circuit behaves like a classical parameter and lies outside our scope.

Second, the symmetry may be irreversible. Many physically natural constraints are not reversible: decoherence in a preferred basis, coarse-graining, or the passage from quantum to classical data. Our example is dephasing $\Deph$, which removes all coherence in a fixed basis. A channel that commutes with $\Deph$ is called dephasing-covariant~\cite{marvian2016,chitambar2016}. Because $\Deph$ has no inverse, it does not generate a group, and the group-theoretic toolbox of equivariant networks does not apply directly. As we shall see, irreversibility by itself is not what matters: dephasing between two blocks is also irreversible, yet it behaves exactly like a group symmetry (Remark~\ref{rem:block}). The property that matters is whether one can \emph{average} onto the symmetric channels without loss, and for dephasing one cannot.

We therefore ask how well a single quantum weight can serve many uses of a layer, and what it costs to respect a symmetry at the same time. Classically both questions are trivial: a classical weight is copied, and a symmetry is enforced by averaging over the group. Quantum mechanically neither tool is available in general, and the answers turn out to depend sharply on the kind of symmetry.

Our results can be summarized in four messages.
\begin{enumerate}
\item \emph{Reuse makes a quantum weight classical} (Theorem~\ref{thm:sharing}). Let $e_n$ be the smallest average error with which one weight state can serve $n$ uses of a layer, by any device with quantum memory that receives the inputs one after the other. Then $e_n$ grows with $n$ to a limit $\Delta$, the distance between the layer and the layers that measure the weight once and keep only the outcome. A quantum weight can be better than its classical description only for a limited number of uses.
\item \emph{For groups, symmetry is free} (Theorem~\ref{thm:price}(a), Proposition~\ref{prop:groupdevices}). If the symmetry is a compact group, devices that respect it at every use do exactly as well as unrestricted devices, for every number of uses. For the designer of a group-equivariant network, weight sharing and equivariance are compatible.
\item \emph{For dephasing, symmetry can cost almost everything} (Theorems~\ref{thm:average}, \ref{thm:symdevices}, \ref{thm:max} and Corollary~\ref{cor:devices}). Averaging onto dephasing-covariant channels necessarily destroys coherence: the best average that keeps populations and damps all coherences equally keeps exactly a fraction $\frac1{d-1}$ of them, where $d\ge2$ is the larger of the input and output dimensions. As a consequence, devices that are symmetric at every use converge to a second, larger distance $\DD\ge\Delta$. For the layers $V_p$ the two distances are as far apart as possible, $\Delta=0$ and $\DD\to1$, and the failure of symmetric devices is visible after a handful of uses. This holds in the average-case distance used throughout, and therefore also in the worst case (Remark~\ref{rem:metric}).
\item \emph{What is lost, and why it matters} (Propositions~\ref{prop:network} and~\ref{prop:classical}). The symmetry condition we impose is exactly what makes a network built from the uses covariant as a whole. The lost part lies in coherences of the output, which a covariant network read out in the computational basis cannot see. Dephasing covariance is thus a strong and somewhat restrictive principle for quantum machine learning, and sharing a weight is one of the few ways around this restriction (Example~\ref{ex:shared}).
\end{enumerate}
Relative to earlier work, the contributions are threefold. The first is a bound for sequential sharing of a quantum weight by devices with arbitrary quantum memory, with an explicit constant and an operational meaning of the limit. The second is a quantitative obstruction to perfect averaging under dephasing covariance, given by the optimal visibility $\frac1{d-1}$. The third is a constructive maximal separation between unrestricted and symmetric sharing, which is already visible after a few uses.

The principal quantitative bounds and the main separation statements are formally verified in Lean; Table~\ref{tab:lean} in Section~\ref{sec:lean} summarizes precisely what is covered and what is not.

The paper is organized as follows. Section~\ref{sec:related} relates our results to earlier work, and Section~\ref{sec:setting} fixes the framework. Section~\ref{sec:sharing} treats sharing without symmetry, Section~\ref{sec:average} the problem of averaging, and Section~\ref{sec:symmetric} combines the two. Section~\ref{sec:separation} constructs the separating layers and explains how the separation should be read. Section~\ref{sec:network} turns to networks and Section~\ref{sec:lean} to verification. Each main result is followed by a discussion of its meaning, and Section~\ref{sec:discussion} collects these conclusions together with the open questions.

\section{Related work}\label{sec:related}

Our results touch on four lines of work: classical limits of repeatedly used quantum systems, averaging onto dephasing-covariant channels, operations with recorded outcomes in the resource theory of coherence, and equivariant learning.

\emph{Sharing.} Several results show that classical behaviour emerges when a quantum system is used or copied many times. A channel is compatible with any number of copies of itself if and only if it is entanglement breaking~\cite{heinosaari2017}; asymptotic cloning is state estimation~\cite{bae2006}; and most outputs of a channel with many outputs are close to measure-and-prepare channels~\cite{brandao2015}. With a data input and for uses in parallel that are symmetric under permutations, the lower bound of Theorem~\ref{thm:sharing} is in substance a de Finetti theorem of Berta et al.~\cite[Theorem~2.3]{berta2021}, with the same rate $n^{-1/2}$, and our strategy of measuring the other uses and conditioning on the results follows Brand\~ao and Harrow~\cite{brandao2017}. We therefore do not present Theorem~\ref{thm:sharing} as a new phenomenon. The theorem of Berta et al.\ also allows linear constraints on the repeated system, and covariance is such a constraint, so for uses in parallel the lower bound of Theorem~\ref{thm:symdevices} follows from it as well. What we add is the sequential case with quantum memory, an elementary proof with an explicit constant, and the operational meaning of the limit; Table~\ref{tab:compare} compares the settings.

The sequential case does not follow directly from the parallel one. The theorems for parallel uses assume, or can enforce, symmetry under permutations of the uses: a parallel device can be made symmetric by permuting its uses at random, which does not change the average error. A sequential device cannot be symmetrized in this way, because each output must be produced before the next input arrives, so the $j$-th use may depend on the earlier uses but not on the later ones. Our proof therefore uses no symmetry at all. As in the argument of Brand\~ao and Harrow, the uses are measured one after the other, and the error is controlled by how much each measurement moves the state of the weight. The new ingredient is causality: it guarantees that the state of each use, conditioned on the earlier outcomes, is the Choi state of a channel (step 4 of the proof of Theorem~\ref{thm:sharing}), so that the rounded object is again a layer.

\begin{table}[t]
\caption{Theorems that reduce a repeatedly used quantum system to a classical description, compared with the present work. $D=d_Ad_B$ and $d_P$ are the dimensions of the data and of the weight.}\label{tab:compare}
\small
\begin{tabular}{@{}p{0.2\textwidth}p{0.24\textwidth}p{0.24\textwidth}p{0.24\textwidth}@{}}
\toprule
 & Berta et al.~\cite[Thm.~2.3]{berta2021} & Monr\`as et al.~\cite{monras2017} & This work \\
\midrule
Uses & parallel, state symmetric under permutations of the uses & parallel test instances, non-signalling protocol & sequential, with quantum memory of any size; parallel as a special case \\
Linear constraints on the parts & yes & no & yes (Theorem~\ref{thm:symdevices}) \\
Figure of merit & trace distance of the reduced state & expected risk of local observables & average Choi distance per use; lower bounds also in the diamond norm \\
Rate & $n^{-1/2}$ & $n^{-1/6}$ & $n^{-1/2}$, constant $(D-\frac12)\sqrt{d_P-1}$; $1-\frac1p$ for $V_p$ \\
Limit as an operational quantity & no & no & yes, $e_n\to\Delta$ and $\esym_n\to\DD$ \\
\bottomrule
\end{tabular}
\end{table} In the context of learning, Monr\`as, Sent\'is and Wittek~\cite{monras2017} showed that a non-signalling protocol that uses a quantum training set for $n$ test instances is matched, in expected risk, by a protocol that measures the training set first, up to an error of order $n^{-1/6}$. Mo and Chiribella~\cite{mo2019} found an instance of the same effect: for learning a rotation from a spin-$j$ particle, a quantum memory beats every classical one as long as it is used at most $O(j)$ times. Their notion of how long a quantum resource lasts goes back to the degradation of quantum reference frames~\cite{bartlett2006}; in contrast, coherence can act as a catalyst and be reused without loss~\cite{aberg2014}. De Finetti theorems for processes with linear constraints and arbitrary causal structure were proved, without a rate, in~\cite{costa2025}, and finite de Finetti theorems for channels are in~\cite{ye2026}.

\emph{Averaging.} Yoeli and Gour~\cite{yoeli2026} asked whether the dephasing-covariant channels are the fixed points of a superchannel. Ma and Zhang~\cite{ma2026} showed in a recent preprint that they are not when input and output have equal dimension at least 3, and described the qubit case. Theorem~\ref{thm:average} is proved independently of their work. In addition to the impossibility of a perfect average, it gives the optimal visibility of averages that keep populations, also when the input and output dimensions differ. For equal dimensions at least 3, the statement on groups in Corollary~\ref{cor:group} also follows from~\cite{ma2026}. Superchannels that are covariant under diagonal unitaries are classified in~\cite{chruscinski2026}.

\emph{Recorded outcomes.} In the resource theory of coherence, an operation can commute with dephasing even though none of its Kraus decompositions consists of operators that each commute with it; the dephasing-covariant operations form a strictly larger class than these \emph{selective} ones~\cite{liu2017,chitambar2016}. The difference between $\Delta$ and $\DD$ studied below is a quantitative version of this gap for measurements whose outcome is recorded. We add three points: a distance in place of a strict inclusion, parts that are coarse-grained channels rather than single Kraus operators, and an unknown weight that hides the non-covariant parts for every weight state.

\emph{Symmetry.} Equivariant quantum neural networks are built for groups~\cite{meyer2023,nguyen2024}. Classical networks that are equivariant with respect to categories, which can include irreversible maps, are studied in~\cite{maruyama2025}. Our starting point was categorical deep learning~\cite{gavranovic2024}, which describes weight sharing and equivariance by algebraic laws; the present paper does not rely on this language.

We searched the literature on de Finetti theorems, on programmable and reused quantum resources, and on the resource theory of coherence, and did not find Theorems~\ref{thm:price}, \ref{thm:small} and~\ref{thm:max}, or the sequential case of Theorem~\ref{thm:symdevices}.

\section{Setting}\label{sec:setting}

All systems are finite-dimensional. Channels are completely positive trace-preserving maps; $\norm\cdot_1$ denotes the trace norm and $\norm\cdot_2$ the Hilbert--Schmidt norm.

\paragraph{Layers.} A \emph{layer} is a channel $V:P\otimes A\to B$. The weight is a state $q$ of $P$, and the data live in $A$. We write $V_q=V(q\otimes\cdot)$ for the channel programmed by $q$, $d_P$, $d_A$, $d_B$ for the dimensions, and $D=d_Ad_B$. The Choi state of $V$ is
\[
J_V=(\mathrm{id}\otimes V)(\Phi_{P'P}\otimes\Phi_{A'A})\quad\text{on }P'A'B,
\]
where $\Phi$ is the normalized maximally entangled state. We compare layers by $\frac12\norm{J_V-J_{V'}}_1\in[0,1]$. This is an average-case figure of merit: both the weight and the data are halves of maximally entangled states, so the distance measures how well one layer imitates another on a typical weight and a typical input, rather than in the worst case.

\begin{remark}[Average case and worst case]\label{rem:metric}
The worst-case distance of two layers is the diamond distance $\frac12\norm{V-V'}_\diamond$, the largest distinguishability over all inputs, including inputs entangled with a reference. It is at least $\frac12\norm{J_V-J_{V'}}_1$, because the Choi state arises from one particular input. Every \emph{lower} bound on an error in this paper therefore remains valid if the error of each use is measured in the diamond norm; in particular, Corollary~\ref{cor:devices} bounds the worst-case error of symmetric devices from below. The \emph{upper} bounds are average-case statements. Where an error is exactly zero, as for the perfect device for $V_p$, the channels coincide and the error is zero in every metric.
\end{remark}

\paragraph{Classical weights.} A \emph{classical-weight layer} measures the weight and uses only the outcome,
\begin{equation}\label{eq:cw}
C(q\otimes\rho)=\sum_y\Tr(M_yq)\,C_y(\rho),
\end{equation}
with a measurement $\{M_y\}$ on $P$ and channels $C_y:A\to B$, the \emph{parts} of $C$. In such a layer the weight acts only through a classical record, which can be copied at will. Let $\CW$ be the set of these layers; it is convex and compact. The distance
\[
\Delta(V)=\min_{C\in\CW}\tfrac12\norm{J_V-J_C}_1
\]
quantifies how much $V$ depends on its weight in a genuinely quantum way. It vanishes exactly when the weight could be replaced by a classical description without any loss.

\begin{figure}[t]
\centering
\includegraphics[width=\textwidth]{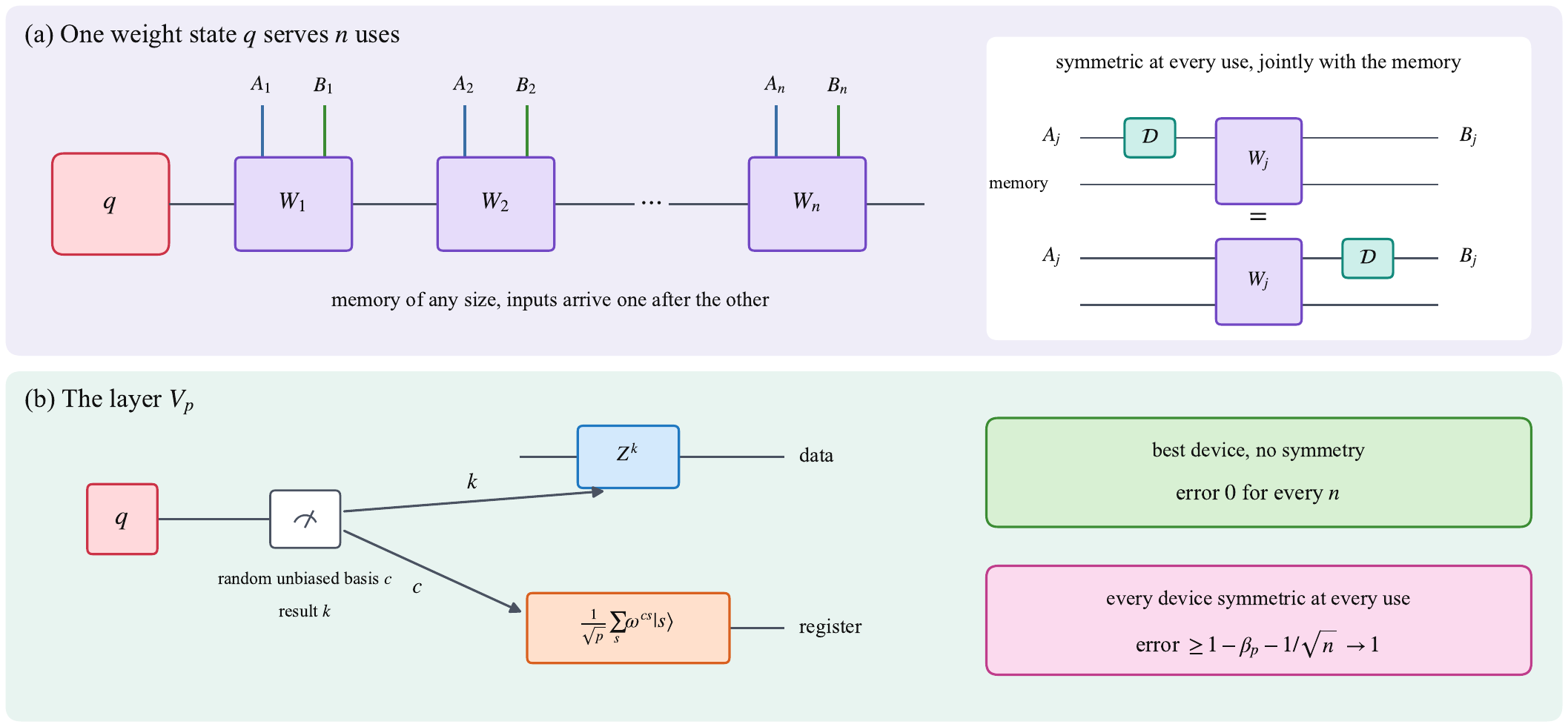}
\caption{(a) A device with quantum memory lets one weight state $q$ serve $n$ uses. It is symmetric at every use if dephasing $\Deph$ can be moved from the input to the output of each use, jointly with the memory and all other systems. (b) The layer $V_p$ of Theorem~\ref{thm:max} measures the weight in one of $p$ mutually unbiased bases, applies a phase that depends on the result, and stores the choice of the basis coherently in a register. Without the symmetry, some device shares its weight without error; every device that is symmetric at every use has the error of Corollary~\ref{cor:devices}.}
\label{fig:devices}
\end{figure}

\paragraph{Devices.} A \emph{device} for $n$ uses receives one weight state, then an input $A_1$, returns $B_1$, receives $A_2$, returns $B_2$, and so on. Between the uses it may keep a quantum memory of any size (Figure~\ref{fig:devices}a). Mathematically, a device is a quantum comb~\cite{chiribella2009}, and uses in parallel are a special case. Let $J_j$ be the Choi state of $P\otimes A_j\to B_j$ when the other inputs are maximally mixed and the other outputs are discarded. The \emph{sharing error} is
\[
e_n(V)=\min_{\text{devices}}\frac1n\sum_{j=1}^n\tfrac12\norm{J_j-J_V}_1 .
\]
Each use is judged on its own. This is a weak demand, so lower bounds on $e_n$ are strong statements: they hold even though the device is never asked to reproduce correlations between uses. Conversely, $e_n=0$ is a weak guarantee: each use on its own behaves like the layer, but uses that are wired together can behave differently (Example~\ref{ex:shared}).

\section{Sharing one quantum weight}\label{sec:sharing}

Our first result answers the question without symmetry: how well can one weight state serve $n$ uses?

\begin{theorem}\label{thm:sharing}
Let $d_P\ge2$. For every layer $V$ and every $n\ge1$,
\[
\Delta(V)-\Big(D-\frac12\Big)\sqrt{\frac{d_P-1}n}\ \le\ e_n(V)\ \le\ \Delta(V).
\]
Moreover, $e_n(V)$ is non-decreasing in $n$. Hence $e_n(V)\to\Delta(V)$.
\end{theorem}

The upper bound in Theorem~\ref{thm:sharing} is achieved by the obvious strategy: measure the weight once, keep the outcome, and use it at every step. The lower bound shows that, in the limit, nothing better is possible, however large the quantum memory and however cleverly the uses are scheduled. Since $e_n$ cannot decrease, every additional use either costs something or is free; it never helps. In short, a quantum weight that is reused many times is worth exactly as much as the best classical record one can extract from it, and $\Delta$ measures what is lost in this reduction.

The idea of the proof is simple. We measure the uses one after the other and watch the state of the weight register $P'$. Each measurement may disturb it, but the squared disturbances add up to at most $1-1/d_P$, because the purity of the register can only grow from $1/d_P$ to at most $1$. On average a single use therefore disturbs the register very little, and a use that does not disturb it at all is a classical-weight layer.

\begin{proof}
\emph{Upper bound.} Let $C\in\CW$ attain $\Delta(V)$. Measure $\{M_y\}$ once, store $y$ and apply $C_y$ at every use. Then $J_j=J_C$ for all $j$.

\emph{Monotonicity.} Take an optimal device for $n\ge2$ uses and remove the use with the largest error: feed it a maximally mixed state and discard its output. The other $J_j$ do not change, and their average error is at most $e_n(V)$.

\emph{Lower bound, step 1: an invertible measurement.} On $\CC^D$ let $\ket{v_f}=D^{-1/2}\sum_kf_k\ket k$ with $f\in\{1,i,-1,-i\}^D$. With probability $\frac D{2D-1}$ measure with the $4^D$ effects $\frac D{4^D}\ketbra{v_f}{v_f}$, otherwise in the basis $\ket k$. Averaging over the phases gives
\[
D^2\,\EE_f\bra{v_f}X\ket{v_f}\,\ketbra{v_f}{v_f}=X+\Tr(X)\one-\diag(X).
\]
So, with the effects $E_y$ of this measurement and
\[
F_f=(2D-1)\ketbra{v_f}{v_f},\qquad F_k=\tfrac{2D-1}{D-1}\big(\ketbra kk-\one\big),
\]
every operator satisfies $X=\sum_y\Tr(E_yX)F_y$, and $\norm{F_y}_1=2D-1$ for all $y$. For $D=1$ the basis measurement is omitted.

\emph{Step 2: small movements.} Fix a device and let $\omega$ be its Choi state on $P'A'_1B_1\cdots A'_nB_n$. Measure each $A'_jB_j$ as in step 1, with outcome $y_j$. For a history $z=(y_1,\dots,y_{j-1})$ with probability $q_z$ let $\tau^z$ be the state of $P'$ given $z$. Since $\tau^z=\sum_yq_{y|z}\tau^{zy}$, the cross terms vanish and
\[
\sum_yq_{y|z}\norm{\tau^{zy}-\tau^z}_2^2=\sum_yq_{y|z}\Tr(\tau^{zy})^2-\Tr(\tau^z)^2 .
\]
The sum over all steps telescopes. It starts at $\Tr(\one/d_P)^2=1/d_P$ and ends at most at 1, so
\begin{equation}\label{eq:energy}
\sum_{j=1}^n\EE\,\norm{\tau^{(y_1\cdots y_j)}-\tau^{(y_1\cdots y_{j-1})}}_2^2\le1-\frac1{d_P}.
\end{equation}

\emph{Step 3: rounding.} Let $\omega^z$ be the state of $P'A'_jB_j$ given $z$, and $\sigma_j=\sum_zq_z\,\tau^z\otimes\omega^z_{A'_jB_j}$. By step 1,
\[
\omega^z-\tau^z\otimes\omega^z_{A'_jB_j}=\sum_yq_{y|z}\,(\tau^{zy}-\tau^z)\otimes F_y .
\]
With $\norm\cdot_1\le\sqrt{d_P}\norm\cdot_2$ on $P'$ and Jensen's inequality,
\begin{equation}\label{eq:round}
\norm{J_j-\sigma_j}_1\le(2D-1)\sqrt{d_P}\,\Big(\EE\,\norm{\tau^{(y_1\cdots y_j)}-\tau^{(y_1\cdots y_{j-1})}}_2^2\Big)^{1/2}.
\end{equation}

\emph{Step 4: $\sigma_j$ belongs to a classical-weight layer.} Histories with $q_z=0$ do not contribute to $\sigma_j$ and are left out, so that all conditional states are defined. The register $P'$ and the outcomes $z$ exist before $A_j$ enters. By causality $\omega^z_{A'_j}=\one/d_A$, so $\omega^z_{A'_jB_j}$ is the Choi state of a channel $C_z$. The operators $M_z=d_Pq_z(\tau^z)^T$ are positive, and they sum to $\one$ because $\sum_zq_z\tau^z=\one/d_P$. Hence $\sigma_j$ is the Choi state of $\sum_z\Tr(M_zq)\,C_z(\rho)$.

\emph{Step 5: average.} By convexity $\frac1n\sum_j\sigma_j$ also belongs to a classical-weight layer. Using \eqref{eq:round}, the concavity of the square root and \eqref{eq:energy},
\[
\Delta(V)\le\frac1n\sum_j\tfrac12\norm{J_V-J_j}_1+\frac{2D-1}2\sqrt{\frac{d_P}n\Big(1-\frac1{d_P}\Big)} .
\]
Minimizing over devices gives the claim.
\end{proof}

\begin{remark}
One weight serves every number of uses without error if and only if $V$ is a classical-weight layer, since $\CW$ is closed. An entropic proof with the chain rule and Pinsker's inequality replaces $d_P-1$ by $2\ln d_P$, which is better for $d_P\ge4$.
\end{remark}

\begin{example}\label{ex:swap}
If a layer outputs its weight, $V(q\otimes\rho)=q$, then $e_n(V)=(1-\frac1d)(1-\frac1n)$ with $d=d_P$. This is optimal cloning~\cite{keyl1999} in the language of sharing. Figure~\ref{fig:numbers}a shows $e_2$ and $\Delta$ for the layers in which a qubit weight interacts with a data qubit by $e^{-i\theta\,\mathrm{SWAP}}$ and is then discarded. They interpolate between a layer that ignores its weight ($\theta=0$) and this example ($\theta=\pi/2$). For a weak interaction, two uses are almost free, but many uses are not.
\end{example}

Theorem~\ref{thm:sharing} can be read as the no-broadcasting principle~\cite{barnum1996} in operational form: if a quantum weight could serve many uses faithfully, its information could be broadcast, which is impossible unless it is effectively classical. Two consequences are worth stating for applications. First, any advantage of a quantum weight over its classical description is a resource that is consumed by reuse. It can be significant for few uses, as Example~\ref{ex:swap} and the result of Mo and Chiribella~\cite{mo2019} show, but it vanishes in the limit. Second, the theorem gives a clear design rule: if a layer is to be applied very many times, one loses nothing in the limit by measuring its weight once and storing a classical parameter.

\section{Averaging over a symmetry without inverses}\label{sec:average}

For a group, the standard way to make a layer symmetric is to average it over the group. This section asks whether an analogous procedure exists for dephasing.

\paragraph{Dephasing covariance.} Let $\Deph$ be the dephasing channel in a fixed basis of each system. A channel $f:A\to B$ is \emph{covariant} if $f\circ\Deph_A=\Deph_B\circ f$: dephasing the input has the same effect as dephasing the output. We index Choi matrices by pairs $(i,a)$ of an input and an output label. Comparing $f(\ketbra ij)$ before and after dephasing shows that $f$ is covariant if and only if its Choi matrix has no \emph{forbidden} entries, namely entries at $\big((i,a),(j,b)\big)$ with
\[
(i=j,\ a\ne b)\quad\text{or}\quad(i\ne j,\ a=b).
\]
The allowed entries are the \emph{populations} ($i=j$, $a=b$), which describe how classical inputs are mapped to classical outputs, and the \emph{coherences} ($i\ne j$, $a\ne b$), which describe how input coherence is turned into output coherence. Let $\Cov$ be the set of covariant channels.

\paragraph{Averages.} For a group with actions $\alpha_g$ on $A$ and $\beta_g$ on $B$, the twirl replaces $f$ by the average of $\beta_g^{-1}\circ f\circ\alpha_g$. The result is equivariant, and equivariant channels are left unchanged, so the twirl is a projection onto the symmetric channels. Without inverses this formula has no meaning, and we take its two properties as a definition. We call a superchannel $\Lambda$ an \emph{average} if $\Lambda(f)\in\Cov$ for every channel $f:A\to B$. It has \emph{visibility} $\lambda\in[0,1]$ if
\[
\Lambda(f)=\lambda f+(1-\lambda)\,f\circ\Deph\qquad\text{for all }f\in\Cov .
\]
An average with visibility $\lambda$ keeps the populations of every covariant channel and damps its coherences by the factor $\lambda$. A perfect average, the analogue of the twirl, has $\lambda=1$.

\begin{theorem}\label{thm:average}
Let $d_A,d_B\ge2$ and $d=\max(d_A,d_B)$. An average with visibility $\lambda$ exists if and only if $\lambda\le\frac1{d-1}$.
\end{theorem}

The average that attains the bound multiplies the Choi matrix entrywise with
\begin{equation}\label{eq:M}
M_\lambda=\one\otimes\one+\lambda\,(E_A-\one)\otimes(E_B-\one),
\end{equation}
where $E$ is the matrix with all entries 1. It keeps populations, multiplies coherences by $\lambda$ and deletes the forbidden entries. The proof is in Appendix~\ref{app:average}.

Theorem~\ref{thm:average} says that there is no way to symmetrize an arbitrary channel with respect to dephasing without damaging channels that are already symmetric. Any procedure that always produces a covariant channel must also erase a fraction $1-\frac1{d-1}$ of the coherent part of covariant channels, and this fraction grows with the dimension: for large systems an average keeps almost none of it. In practice this means that one cannot, for instance, train an unconstrained layer and afterwards project it onto the dephasing-covariant layers without loss, as one can for a group.

\begin{remark}\label{rem:averages}
Visibility asks for two things: the populations of covariant channels are kept, and all coherences are damped by the same factor. Both are needed for the value $\frac1{d-1}$. Entrywise multiplication with $\one+\ketbra uv+\ketbra vu$, for one coherence $(u,v)$, is an average that keeps this coherence completely and deletes the others. For $d_A=3$ and $d_B=2$, the following average keeps $\frac35$ of every coherence, more than $\frac12$. It replaces the population at $(i,a)$ by $\frac45$ of itself plus $\frac15$ of the population at $(i,1-a)$, multiplies coherences by $\frac35$, deletes the entries with $i=j$, $a\ne b$, and replaces the entry at $\big((i,a),(j,a)\big)$, $i\ne j$, by $\frac15\sum_cJ_{(i,c),(j,c)}$, which is 0 on Choi matrices of channels. It is completely positive, but it changes the populations of covariant channels. We do not know the best value for averages of this kind.
\end{remark}

\begin{corollary}\label{cor:group}
If $d\ge3$, no action of a compact group on $A$ and $B$ by unitaries has $\Cov$ as its set of equivariant channels. If $d_A=d_B=2$, the covariant channels are the channels that commute with $\rho\mapsto Z\rho Z$.
\end{corollary}
\begin{proof}
The twirl over such a group would be an average with $\lambda=1>\frac1{d-1}$. For two qubits, $M_1$ is the indicator of the blocks $\{00,11\}$ and $\{01,10\}$, and the same multiplication is done by averaging over $\{\one,Z\}$.
\end{proof}

For $d_A=d_B\ge3$ the statement on groups also follows from~\cite{ma2026}. Dephasing covariance is therefore a symmetry of a genuinely new kind only from dimension 3 on; for a single qubit it is an ordinary $\ZZ_2$ symmetry.

\begin{remark}\label{rem:block}
Irreversibility alone does not make averaging fail. Let $Z$ be diagonal with entries $\pm1$, on $A$ and on $B$, and $\mathcal E(X)=\frac12(X+ZXZ)$. It removes the coherence between the two eigenspaces of $Z$ and has no inverse. Since conjugation by $Z$ equals $2\mathcal E-\mathrm{id}$, a channel commutes with $\mathcal E$ if and only if it commutes with conjugation by $Z$. So the twirl over $\{\one,Z\}$ is a perfect average, and Theorem~\ref{thm:price}(a) below applies. Full dephasing $\Deph$ is itself the twirl over the diagonal unitaries, but covariance under these unitaries is a strictly smaller class than dephasing covariance~\cite{marvian2016}. What matters is therefore not the missing inverse but whether the covariant channels are the fixed points of a perfect average. For $\Deph$ this fails from dimension 3 on.
\end{remark}

Theorem~\ref{thm:average}, Corollary~\ref{cor:group} and Remark~\ref{rem:block} thus locate the obstruction precisely. It is not irreversibility as such, since block dephasing is irreversible and has a perfect average. It is the absence of a perfect average onto the symmetric channels. This gives a test that applies to any proposed symmetry beyond groups: if the symmetric channels are the fixed points of some perfect average, the group-theoretic results below carry over; if not, a price may have to be paid, and Theorem~\ref{thm:average} quantifies it for dephasing.

\section{Sharing with the symmetry}\label{sec:symmetric}

We now combine the two previous sections. From here on the layer $V$ is covariant for every weight state, and we ask how well it can be shared by devices that respect the symmetry.

Let $\DD(V)$ be the smallest distance to a classical-weight layer \eqref{eq:cw} \emph{all of whose parts $C_y$ are covariant}. Clearly $\DD\ge\Delta$: the classical description of the weight is now required to respect the symmetry branch by branch, not only on average. For a group $G$ we define $\Delta_G$ in the same way with $G$-equivariant layers and parts.

\begin{theorem}\label{thm:price}
(a) If a compact group $G$ acts by unitaries and $V$ is $G$-equivariant for every weight state, then $\Delta_G(V)=\Delta(V)$.

(b) For dephasing, with $d_A,d_B\ge2$, $d=\max(d_A,d_B)$ and $\kappa(V)=\frac12\norm{J_V-J_{V\circ(\mathrm{id}\otimes\Deph)}}_1$,
\[
\Delta(V)\le\DD(V)\le\Delta(V)+\frac{d-2}{d-1}\,\kappa(V).
\]
\end{theorem}
\begin{proof}
Let $C$ attain $\Delta(V)$. In case (a), twirl $C$ on the data. All parts become equivariant, $V$ does not change, and the trace distance does not increase. In case (b), apply the average $\Lambda$ with the multiplier \eqref{eq:M} and $\lambda=\frac1{d-1}$ to the data. Then $\Lambda(C)$ has covariant parts. On Choi states, entrywise multiplication with a positive matrix with unit diagonal is a channel, so $\frac12\norm{\Lambda(J_V)-\Lambda(J_C)}_1\le\Delta(V)$. Moreover $J_V-\Lambda(J_V)=(1-\lambda)(J_V-J_{V\circ(\mathrm{id}\otimes\Deph)})$. The triangle inequality gives (b).
\end{proof}

In words, for a group the best classical description of the weight can always be chosen symmetric: averaging each part over the group costs nothing, because the layer itself is unchanged by the average. For dephasing, the same strategy with the best available average gives an upper bound on the price $\DD-\Delta$. It is proportional to $\kappa(V)$, which measures how strongly the layer depends on coherence in its input; a layer that ignores input coherence pays nothing. The factor $\frac{d-2}{d-1}$ vanishes for qubits, consistent with Corollary~\ref{cor:group}. Section~\ref{sec:separation} shows that the price can indeed come close to its largest possible value.

The distance $\DD$ has an operational meaning. We call a device \emph{symmetric at every use} if, for every $j$, dephasing $A_j$ before use $j$ has the same effect as dephasing $B_j$ after it, \emph{jointly with all other systems}: the memory, the other uses and any reference systems (Figure~\ref{fig:devices}a). Let $\esym_n(V)$ be the sharing error when only such devices are allowed.

\begin{theorem}\label{thm:symdevices}
For $d_P\ge2$ and every $n\ge1$,
\[
\DD(V)-\Big(D-\frac12\Big)\sqrt{\frac{d_P-1}n}\ \le\ \esym_n(V)\ \le\ \DD(V).
\]
\end{theorem}
\begin{proof}
For the upper bound, measure the weight once, store the outcome and apply the covariant part at every use. For the lower bound, we repeat the proof of Theorem~\ref{thm:sharing}. We only have to show that the channels $C_z$ of step 4 are covariant. Symmetry at use $j$ means that dephasing $A'_j$ and dephasing $B_j$ have the same effect on the full state $\omega$. Measuring the other uses and discarding $P'$ act on other systems, so the conditional states $\omega^z_{A'_jB_j}$ have the same property.
\end{proof}

Theorem~\ref{thm:symdevices} is the symmetric counterpart of Theorem~\ref{thm:sharing}: no quantum memory and no scheduling of the uses can beat the best covariant classical description in the long run. The same statement holds for groups, and there it can be sharpened to every finite number of uses. For a group we call a device \emph{symmetric at every use} if, for every $j$ and $g$, applying $\alpha_g$ to $A_j$ before use $j$ has the same effect as applying $\beta_g$ to $B_j$ after it, jointly with all other systems, and we let $e^G_n(V)$ be the sharing error of such devices.

\begin{proposition}\label{prop:groupdevices}
If a compact group $G$ acts by unitaries and $V$ is $G$-equivariant for every weight state, then $e^G_n(V)=e_n(V)$ for every $n$.
\end{proposition}
\begin{proof}
Take any device. Before use $j$, draw $g$ from the Haar measure and apply $\alpha_g$ to $A_j$. After the use, apply $\beta_g^{-1}$ to $B_j$ and forget $g$. A further $\alpha_h$ at the input is absorbed into the average over $g$ and becomes $\beta_h$ at the output, so the new device is symmetric at every use. Its Choi state $J_j$ is replaced by the twirl of $J_j$. The twirl is a channel and leaves $J_V$ unchanged, so the distance to $J_V$ does not increase.
\end{proof}

For the designer of a group-equivariant network, Proposition~\ref{prop:groupdevices} is good news: enforcing the symmetry at every use never makes sharing harder, whatever the number of uses. The rest of the paper shows that this comfortable situation does not extend to dephasing.

Symmetry at every use is required jointly with the memory and the other uses, and one may ask whether this is the right requirement. If each use is only required to be covariant on its own, nothing is lost for the layers of Section~\ref{sec:separation} (see Section~\ref{sec:read}), so the choice matters. The joint condition is the one a network needs. Suppose the uses of a device are wired into a network: the output of a use is fed into the input of a later use, is an output of the network, or is discarded, and the inputs that are not fed are the inputs of the network.

\begin{proposition}\label{prop:network}
If a device is symmetric at every use, every network wired from its uses in this way is a covariant channel from the inputs to the outputs of the network, for every weight state.
\end{proposition}
\begin{proof}
Dephase all inputs of the network, and go through the uses in order. If $A_j$ is fed by an earlier output, that output is already dephased. Dephasing $A_j$ before use $j$ has the same effect on everything as dephasing $B_j$ after it, so all inputs and outputs of all uses end up dephased, using $\Deph\circ\Deph=\Deph$. Conversely, dephase all outputs of the network, and add dephasing to discarded outputs, which changes nothing since $\Tr\circ\Deph=\Tr$. Going through the uses backwards, dephasing $B_j$ moves to $A_j$ and from there to the output that feeds it. Both sides are thus equal to the network with all inputs and outputs of all uses dephased.
\end{proof}

Covariance of each use on its own does not suffice: in Example~\ref{ex:shared}, two layers share one weight, each of them is covariant for every weight state, and yet the network they form is not covariant. The joint condition is therefore the natural one whenever the whole network, and not only each layer, is meant to respect the symmetry. Its price is that a covariant network read out with a diagonal observable cannot use the coherence of its input (Proposition~\ref{prop:classical}). So the joint condition is the right requirement when the symmetry is part of the specification of the whole computation, and too strong when one only wants each layer to respect it.

A third condition lies between the two: the whole device commutes with dephasing of all inputs and all outputs at once. The proof of Theorem~\ref{thm:symdevices} does not carry over to it, because measuring the other uses need not leave covariant conditional channels. For the layer of Theorem~\ref{thm:small} and two uses, a semidefinite program gives the error $0.017$ under this condition, against $0.044$ under symmetry at every use (Section~\ref{sec:read}). We do not know its limit.

\section{A maximal separation}\label{sec:separation}

We now show that for dephasing the price of symmetry can be as large as possible: there are layers that can be shared perfectly, but not symmetrically.

\subsection{The smallest example}

We begin with the smallest example we know, which already shows the mechanism. Let the weight be a qubit, $d_A=2$ and $d_B=3$. For $y=0,1,2,3$ put
\[
\ket{m_y}=\tfrac1{\sqrt2}(\ket0+i^y\ket1),\quad M_y=\tfrac12\ketbra{m_y}{m_y},\quad
T_y\ket0=\tfrac1{\sqrt2}(i^y\ket0+i^{-y}\ket1),\quad T_y\ket1=\ket2,
\]
and $V(q\otimes\rho)=\sum_y\Tr(M_yq)\,T_y\rho T_y^\dagger$.

\begin{theorem}\label{thm:small}
$V$ is covariant for every weight state, $\Delta(V)=0$ and $\DD(V)=\frac{\sqrt2-1}4\approx0.104$.
\end{theorem}

\begin{proof}
$V$ is a classical-weight layer, so $\Delta(V)=0$. Since $\Tr(M_yq)=\frac14(1+i^yq_{01}+i^{-y}q_{10})$, the sum over $y$ removes the phases $i^{\pm2y}$ of the forbidden entries of $T_y\ketbra00T_y^\dagger$, and
\[
V(q\otimes\ketbra01)=\tfrac1{\sqrt2}\big(q_{10}\ket0+q_{01}\ket1\big)\bra2 .
\]
So $V$ is covariant, although no single $T_y$ is.

\emph{Lower bound.} Write $u=(0,0)$, $v=(0,1)$ and $w=(1,2)$ for pairs of input and output labels, and consider on $P'A'B$
\[
W=\ketbra{1u}{0w}+\ketbra{0v}{1w}+\text{h.c.}
\]
The two pairs of vectors are disjoint, so $\norm W=1$. A direct calculation gives $\Tr(WJ_V)=\frac1{\sqrt2}$. Let $\sigma=\sum_y\varphi_y\otimes N_y$ be the Choi state of a classical-weight layer with covariant parts, with states $\varphi_y$, $N_y\ge0$, $\Tr_BN_y=r_y\one/2$ and $\sum_yr_y=1$. Drop the index $y$. The entry $N_{uv}$ is forbidden. For phases $\mu,\nu$, the expectation value of $N$ in the vector $\mu\ket u+\nu\ket v-\ket w$ is nonnegative. The best phases give
\[
2\abs{N_{uw}}+2\abs{N_{vw}}\le N_{uu}+N_{vv}+N_{ww}\le r .
\]
Off-diagonal entries of a qubit state are at most $\frac12$ in modulus, so $\Tr(W\sigma)\le\sum_y(\abs{(N_y)_{uw}}+\abs{(N_y)_{vw}})\le\frac12$. Therefore $\frac12\norm{J_V-\sigma}_1\ge\frac12\Tr W(J_V-\sigma)\ge\frac12\big(\frac1{\sqrt2}-\frac12\big)=\frac{\sqrt2-1}4$.

\emph{Upper bound.} Keep the measurement. In the Choi matrix of each $T_y$ delete the forbidden entries and divide the coherences by $\sqrt2$. The result is the sum of two positive rank-one matrices, so it is the Choi matrix of a covariant channel. The difference to $J_V$ is $\frac{\sqrt2-1}8W$. Its trace norm is $\frac{\sqrt2-1}2$, because $W$ has the eigenvalues $\pm1$, each twice, and 0.
\end{proof}

Why does the symmetry cost something here? A part that is not covariant may send $\ket0$ to a superposition of two levels. Such a superposition carries $\sqrt2$ times more coherence with $\ket2$ than two levels without mutual coherence can. Covariance forbids this superposition in every part, but in the layer $V$ the unknown weight hides it: averaged over the four outcomes, the forbidden entries cancel. A classical description of the weight has to record the outcome, and once the outcome is recorded the cancellation is no longer available. This is the gap between ``covariant on average'' and ``covariant in every branch'' discussed in the introduction.

\subsection{The layers \texorpdfstring{$V_p$}{Vp}}

The same mechanism can be amplified by letting the weight be measured in many complementary bases. Let $p$ be an odd prime, $\omega=e^{2\pi i/p}$, $P=A=\CC^p$ and $B=\CC^p\otimes\CC^p$. For $c,k\in\ZZ_p$ put
\begin{equation}\label{eq:Vp}
\ket{u_{ck}}=\frac1{\sqrt p}\sum_x\omega^{kx+cx^2}\ket x,\qquad
T_{ck}\ket i=\omega^{ki}\ket i\otimes\frac1{\sqrt p}\sum_s\omega^{cs}\ket s .
\end{equation}
For fixed $c$ the vectors $\ket{u_{ck}}$ form a basis, and the $p$ bases are mutually unbiased~\cite{wootters1989}: $\abs{\braket{u_{ck}}{u_{c'k'}}}=p^{-1/2}$ for $c\ne c'$. The layer
\[
V_p(q\otimes\rho)=\sum_{c,k}\tfrac1p\bra{u_{ck}}q\ket{u_{ck}}\;T_{ck}\,\rho\,T_{ck}^\dagger
\]
chooses one of the bases at random, measures the weight in it, applies the phase $Z^k$ to the data, and writes $c$ into a register in the Fourier basis (Figure~\ref{fig:devices}b).

\begin{theorem}\label{thm:max}
$V_p$ is covariant for every weight state, $\Delta(V_p)=0$ and
\[
\DD(V_p)=1-\beta_p,\qquad
\beta_p=\frac1p\max_{k_0,\dots,k_{p-1}}\Big\|\sum_c\ketbra{u_{ck_c}}{u_{ck_c}}\Big\|\le\frac1p+\frac{p-1}{p^{3/2}} .
\]
Hence $\DD(V_p)\to1$ for $p\to\infty$.
\end{theorem}

\begin{figure}[t]
\centering
\includegraphics[width=\textwidth]{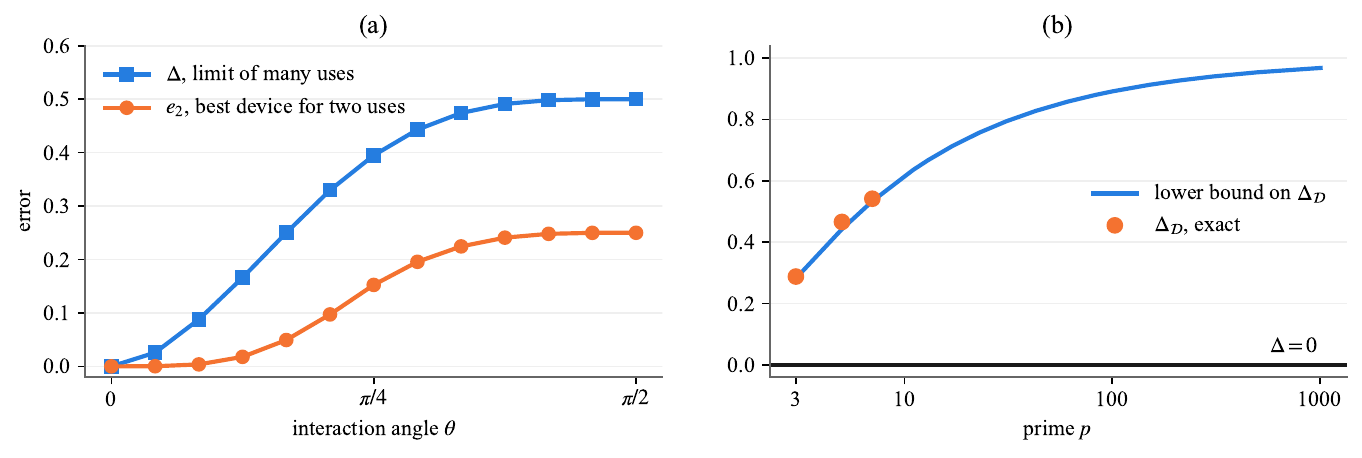}
\caption{(a) Error of sharing one qubit weight that acts on the data by $e^{-i\theta\,\mathrm{SWAP}}$ (Example~\ref{ex:swap}), computed with semidefinite programs. (b) The separation of Theorem~\ref{thm:max}: exact values $1-\beta_p$ for $p=3,5,7$ and the lower bound $1-\frac1p-\frac{p-1}{p^{3/2}}$. Without the symmetry the error is 0.}
\label{fig:numbers}
\end{figure}

The exact values are $0.288$, $0.466$ and $0.541$ for $p=3,5,7$ (Figure~\ref{fig:numbers}b), and the upper bound on $\beta_p$ gives $\DD(V_{101})\ge0.891$.

\begin{proof}[Proof of everything except $\DD(V_p)\le1-\beta_p$]
$V_p$ is a classical-weight layer, so $\Delta(V_p)=0$.

\emph{Step 1: the Choi state.} We write basis vectors of $P'A'B$ as $\ket x\ket i\ket{i',s}$. Let $\ket{t_{ck}}$ be the normalized Choi vector of $T_{ck}$, with entries $\frac1p\omega^{ki+cs}$ at $i'=i$. The measurement vectors appear complex conjugated in $J_{V_p}$, so
\begin{equation}\label{eq:K}
J_{V_p}=\frac1{p^2}K,\qquad K=\sum_{c,k}\ketbra{\bar u_{ck}}{\bar u_{ck}}\otimes\ketbra{t_{ck}}{t_{ck}} .
\end{equation}
Summing over $c$ and $k$ shows that the entry of $K$ between $(x,i,i',s)$ and $(\tilde x,j,j',\tilde s)$ is $\frac1p$ if
\begin{equation}\label{eq:sectors}
i'=i,\quad j'=j,\quad i-x=j-\tilde x,\quad s-x^2=\tilde s-\tilde x^2,
\end{equation}
and 0 otherwise. It follows that $K$ is a projector of rank $p^2$. If $i=j$, then \eqref{eq:sectors} implies $x=\tilde x$ and $s=\tilde s$. If $i\ne j$, the outputs $(i,s)$ and $(j,\tilde s)$ differ. So there are no forbidden entries, for any weight.

\emph{Step 2: products with a covariant part.} Let $\varphi$ be a state of $P'$ and $N$ the Choi state of a covariant channel. By \eqref{eq:K},
\[
\Tr K(\varphi\otimes N)=\sum_{c,k}a_{ck}\,g_{ck},\qquad a_{ck}=\bra{\bar u_{ck}}\varphi\ket{\bar u_{ck}}\ge0,\quad g_{ck}=\bra{t_{ck}}N\ket{t_{ck}}\ge0 .
\]
In $\sum_kg_{ck}$ only terms with equal inputs $i=j$ survive. There covariance removes all terms with $s\ne\tilde s$, and with them the phases $\omega^{c(\tilde s-s)}$. So for \emph{every} $c$
\[
\sum_kg_{ck}=\frac1p\sum_{i,s}N_{(i,i,s),(i,i,s)}\le\frac1p ,
\]
and therefore $\Tr K(\varphi\otimes N)\le\frac1p\sum_c\max_ka_{ck}\le\beta_p$.

\emph{Step 3: conclusion.} The Choi state $\sigma$ of a classical-weight layer with covariant parts is a mixture of such products. Since $0\le K\le\one$ and $\Tr KJ_{V_p}=1$, we get $\frac12\norm{J_{V_p}-\sigma}_1\ge\Tr K(J_{V_p}-\sigma)\ge1-\beta_p$.

\emph{Bound on $\beta_p$.} The norm in $\beta_p$ is the largest eigenvalue of the Gram matrix of $p$ vectors, one from each basis. It has unit diagonal and off-diagonal entries of modulus $p^{-1/2}$. Each row therefore has absolute sum $1+(p-1)/\sqrt p$, and by Gershgorin's theorem this bounds the largest eigenvalue. Hence $\beta_p\le\frac1p+\frac{p-1}{p^{3/2}}$.
\end{proof}

The optimal strategy with covariant parts, which shows $\DD(V_p)\le1-\beta_p$, is constructed in Appendix~\ref{app:upper}.

The layers $V_p$ are classical-weight layers, so without the symmetry they can be shared perfectly. With the symmetry, the distance from every classical description with covariant parts tends to its largest possible value 1 as $p$ grows, in the average-case distance and therefore also in the worst case (Remark~\ref{rem:metric}). The proof explains why. A covariant part cannot reveal in its output \emph{which} basis was measured, because that information sits in the phases of the register, which covariance removes. Each covariant part must therefore work for all $p$ bases at once, which requires a weight state close to an eigenvector of all of them. For mutually unbiased bases no such state exists, and $\beta_p$ measures how close one can come. The separation is thus a consequence of complementarity: covariance forces the classical record to be compatible with measurements that are mutually exclusive.

\begin{corollary}\label{cor:devices}
Some device shares the weight of $V_p$ any number of times without error at any use. Every device that is symmetric at every use has average error at least
\[
1-\beta_p-\frac{1-1/p}{\sqrt n}.
\]
\end{corollary}

Theorem~\ref{thm:symdevices} gives the weaker bound with $(p^3-\frac12)\sqrt{(p-1)/n}$ in place of $(1-1/p)/\sqrt n$, since $D=p^3$ and $d_P=p$. The factor $p^3$ comes from the general measurement of step 1 of Theorem~\ref{thm:sharing}. The proof of Corollary~\ref{cor:devices}, in Appendix~\ref{app:finite}, measures each use in a basis adapted to $K$ instead. Both bounds are verified in Lean.

\subsection{How to read the separation}\label{sec:read}

The separation is strong, but it depends on three features that are important for its interpretation.

\emph{The symmetry is required jointly.} The perfect device for $V_p$ measures the weight, stores $(c,k)$ and applies $T_{ck}$ at every use. If we look at one use and ignore the rest, this device is covariant, because $V_p$ is. It violates the symmetry only jointly with the stored outcome or with the other uses. If one asks only that each use on its own is covariant, there is no separation. The cost is therefore the cost of a covariant \emph{network} (Proposition~\ref{prop:network}), not of covariant layers taken one at a time.

\emph{The failure appears after a few uses.} One use is always free of error. A symmetric device can serve one use perfectly and guess the others, so $\esym_n(V)\le1-\frac1n$. By Corollary~\ref{cor:devices}, every symmetric device has error at least $0.07$ for $p=3$ and $n=10$, and at least $0.57$ for $p=101$ and $n=10$. The bound is positive from $n=6$ for $p=3$ and from $n=2$ for $p=101$, and the error tends to 1 when $n$ and $p$ both grow, in any order. For the layer of Theorem~\ref{thm:small}, a semidefinite program gives $\esym_2\approx0.044$, compared with the limit $0.104$. The price of symmetry is therefore not a purely asymptotic phenomenon.

\emph{What is lost cannot be seen in the computational basis.} The diagonal of the output of $V_p$ does not depend on the weight: on each value of the register, it is the diagonal of the input divided by $p$. The same holds for the layer of Theorem~\ref{thm:small}. A symmetric device that ignores the weight therefore reproduces the statistics of all measurements in the computational basis, at every use and for every $n$. The error in Corollary~\ref{cor:devices} is an average distance of Choi states, and it lies entirely in coherences of the output. By Proposition~\ref{prop:classical}, such coherences do not matter for a covariant network with a diagonal observable. They matter if the output is measured in another basis or processed further by operations that are not covariant.

\section{Covariant layers in a network}\label{sec:network}

Is dephasing covariance a useful principle for quantum machine learning? The following observation is a warning.

\begin{proposition}\label{prop:classical}
Let the channel $f$ of a whole network be covariant and let the observable $O$ be diagonal. Then $\Tr(Of(\rho))=\Tr(Of(\Deph(\rho)))$. If the network is a composition of covariant layers, the prediction is obtained from the diagonal of $\rho$ by a product of stochastic matrices.
\end{proposition}
\begin{proof}
$\Tr(Of(\rho))=\Tr(O\,\Deph(f(\rho)))=\Tr(Of(\Deph(\rho)))$. Covariant layers map diagonal states to diagonal states.
\end{proof}

In other words, a dephasing-covariant network that is read out in the computational basis is, in effect, a classical stochastic network acting on the populations of its input: whatever coherence the input carries is invisible at the output. If the task genuinely requires sensitivity to coherence, dephasing covariance of the whole network rules it out. The proposition applies to layers with fixed or independent weights, and by Proposition~\ref{prop:network} to layers that share a weight through a device that is symmetric at every use. It can fail if layers share a weight in another way, even if every layer is covariant for every weight state.

\begin{example}\label{ex:shared}
Let the weight be a qubit, measured with $M_y=\frac14\ketbra{m_y}{m_y}$, $\ket{m_y}=\frac1{\sqrt2}(\ket0+\zeta^y\ket1)$, $\zeta=e^{2\pi i/8}$ and $y=0,\dots,7$. Layer 1 applies $\diag(1,\zeta^{2y})$. Layer 2 applies $\diag(1,\zeta^{-2y})$, a Hadamard gate and dephasing. Since $\Tr(M_yq)$ contains only the phases $1$ and $\zeta^{\pm y}$, the phases $\zeta^{\pm2y}$ average out, and each layer is covariant for every weight. With independent weights, $\langle Z\rangle=0$ for the input $\ket+$ and for the dephased input $\one/2$. With one shared weight the phases cancel, and $\langle Z\rangle=1$ for $\ket+$ but $0$ for $\one/2$.
\end{example}

Sharing a weight can therefore restore a sensitivity to coherence that no layer has on its own. Read together with the previous sections, this example shows the two faces of the same effect: the correlations created by a shared weight are exactly what the joint symmetry condition forbids, and exactly what allows a network of covariant layers to see coherence. Whether this can be exploited in a useful learning task is an open question.

Table~\ref{tab:configs} puts the four ways of supplying weights to the two layers of Example~\ref{ex:shared} side by side. The network can tell the input $\ket+$ from the dephased input $\one/2$ by the expectation value of $Z$ only if it is not covariant as a whole, and of the four configurations only the shared weight with a recorded outcome achieves this. With branch-wise covariant parts, every branch of the network is a composition of covariant channels, and so is their mixture; with a device that is symmetric at every use, covariance follows from Proposition~\ref{prop:network}.

Example~\ref{ex:shared} does not contradict Proposition~\ref{prop:classical}. The proposition assumes that the whole network is covariant. In the example only the individual layers are covariant, and the shared weight makes the network as a whole non-covariant. The two results therefore concern two different symmetry requirements, and Proposition~\ref{prop:network} says which of them a device that is symmetric at every use satisfies: the stronger one.

\begin{table}[t]
\caption{The two layers of Example~\ref{ex:shared} with four ways of supplying the weights or constraining the parts. ``Distinguishes'' refers to the expectation value of $Z$ on the inputs $\ket+$ and $\one/2$.}\label{tab:configs}
\small
\begin{tabular}{@{}p{0.36\textwidth}p{0.17\textwidth}p{0.17\textwidth}p{0.2\textwidth}@{}}
\toprule
Weights & Network covariant & Distinguishes $\ket+$ from $\one/2$ & Reason \\
\midrule
Independent weight states & yes & no ($0$ and $0$) & composition of covariant layers \\
One shared weight, outcome recorded and reused & no & yes ($1$ and $0$) & phases cancel between the layers \\
One shared weight, parts replaced by covariant ones (branch-wise covariance) & yes & no & every branch is covariant \\
Device symmetric at every use & yes & no & Proposition~\ref{prop:network} \\
\bottomrule
\end{tabular}
\end{table}

\section{Verification}\label{sec:lean}

\paragraph{Formal proofs.} We formalized the principal quantitative bounds and the main separation statements in the proof assistant Lean~4~\cite{moura2021} with its library Mathlib~\cite{mathlib2020} (version 4.37.0 of both). Table~\ref{tab:lean} lists what is covered. The proofs have no gaps and use only the three standard axioms of Lean (propositional extensionality, choice, quotients). The formal statements are about Choi matrices. A device is defined there by the conditions that characterize the Choi states of networks with memory~\cite{chiribella2009}: without its output, the input of a use is maximally mixed and independent of everything before it. Lean guarantees that the statements follow from the definitions. Whether the definitions say the same as this paper has to be checked by reading. The repository lists them.

\begin{table}[t]
\centering
\caption{Formal verification. ``Finite groups'' means that the hand proof for compact groups is not formalized. Results not listed, among them Remarks~\ref{rem:averages} and~\ref{rem:block} and Propositions~\ref{prop:groupdevices} and~\ref{prop:network}, are proved by hand only.}
\label{tab:lean}
\small
\begin{tabular}{@{}p{0.2\textwidth}p{0.44\textwidth}p{0.3\textwidth}@{}}
\toprule
Result & Verified in Lean & Lean names \\
\midrule
Theorem~\ref{thm:sharing} & both bounds; not the monotonicity & \texttt{sharing\_lower}, \texttt{sharing\_upper} \\
Theorem~\ref{thm:average} & completely & \texttt{average\_exists}, \texttt{average\_optimal} \\
Corollary~\ref{cor:group} & finite groups, $d\ge3$; not the qubit case & \texttt{no\_group} \\
Theorem~\ref{thm:price} & (a) finite groups, (b) completely & \texttt{group\_price}, \texttt{monoid\_price} \\
Theorem~\ref{thm:symdevices} & completely & \texttt{sharing\_lower}, \texttt{sharing\_upper} \\
Theorem~\ref{thm:small} & completely & \texttt{separation\textsubscript{6}\_exact} \\
Theorem~\ref{thm:max} & covariance, $\Delta=0$, $\DD\ge1-\frac1p-\frac{p-1}{p^{3/2}}$ and the limit; not the exact value & \texttt{J\_cov\_weight}, \texttt{J\_classical}, \texttt{separation}, \texttt{betaBound\_tendsto} \\
Corollary~\ref{cor:devices} & completely, with the explicit bound on $\beta_p$ & \texttt{symmetric\_devices\_fail\_fast}, \texttt{devices\_succeed} \\
Proposition~\ref{prop:classical} & the first statement; not the product of stochastic matrices & \texttt{diagonal\_readout} \\
\bottomrule
\end{tabular}
\end{table}

\paragraph{Numerical checks.} The exact value of Theorem~\ref{thm:max} is proved by hand. The values of $\beta_p$ for $p=3,5,7$ come from an exhaustive search over all $p^p$ choices of $(k_c)$. For larger primes an exhaustive search is not feasible; a local search, which changes one index $k_c$ at a time and starts from 60 random choices (seed 0), gives lower bounds on $\beta_p$ and hence upper bounds on $\DD(V_p)$. For $p=3,5,7$ it finds the exact values. Table~\ref{tab:beta} collects the results. For $p=3$ and $p=5$, the construction of Appendix~\ref{app:upper} was built as a matrix; it is a valid classical-weight layer with covariant parts at distance $1-\beta_p$. The semidefinite programs for $e_2$, $\esym_2$ and the error $0.017$ of Section~\ref{sec:symmetric} were solved with SCS at tolerance $10^{-6}$, and those for $\Delta$ with Clarabel at its default tolerance, through CVXPY. Their values are exact up to these tolerances. As an independent check, the semidefinite programs for $\esym_2$ and for covariance of the whole device were also solved with Clarabel; both solvers give $0.04366$ and $0.01714$ to five digits. For $\Delta$ in Figure~\ref{fig:numbers}a we used an outer approximation with positive partial transpose and an inner approximation with 12 measurement directions, the vertices of an icosahedron on the Bloch sphere. They agree to five digits. Apart from the local search for $\beta_p$, no random numbers are used.

\begin{table}[t]
\caption{The separation of Theorem~\ref{thm:max}. For $p\le7$, $\beta_p$ and $\DD(V_p)=1-\beta_p$ are exact (exhaustive search). For $p\ge11$, the local search gives a lower bound on $\beta_p$ and hence an upper bound on $\DD(V_p)$. The last column is the analytical lower bound $1-\frac1p-\frac{p-1}{p^{3/2}}$, which is verified in Lean.}\label{tab:beta}
\begin{tabular}{@{}rlll@{}}
\toprule
$p$ & $\beta_p$ & $\DD(V_p)$ & analytical lower bound on $\DD(V_p)$ \\
\midrule
3 & $0.712386$ & $0.2876$ & $0.2818$ \\
5 & $0.534296$ & $0.4657$ & $0.4422$ \\
7 & $0.458704$ & $0.5413$ & $0.5332$ \\
11 & $\ge0.333260$ & $\le0.6667$ & $0.6350$ \\
13 & $\ge0.300684$ & $\le0.6993$ & $0.6671$ \\
17 & $\ge0.253273$ & $\le0.7467$ & $0.7129$ \\
19 & $\ge0.236720$ & $\le0.7633$ & $0.7300$ \\
23 & $\ge0.210619$ & $\le0.7894$ & $0.7571$ \\
\bottomrule
\end{tabular}
\end{table}

\section{Discussion}\label{sec:discussion}

Taken together, the results give a fairly complete picture of how weight sharing and symmetry interact when the weight is quantum.

\begin{enumerate}
\item \emph{A reused quantum weight is a classical weight.} However the uses are organized and whatever memory is available, the long-run behaviour of a shared weight state is that of a classical record extracted from it (Theorem~\ref{thm:sharing}). Quantum weights can offer an advantage only over a limited number of uses, and $\Delta$ quantifies what is ultimately lost.
\item \emph{Group symmetry and sharing are compatible.} For compact groups, enforcing the symmetry at every use never makes sharing harder (Theorem~\ref{thm:price}(a) and Proposition~\ref{prop:groupdevices}). The averaging argument behind this is the same one that makes equivariant networks easy to construct.
\item \emph{For dephasing, symmetry on average and symmetry in every branch are different, and the difference can be maximal.} A classical description of a covariant layer may need branches that are not covariant, whose violations cancel only on average. Recording the branch, which is unavoidable when the weight is shared, exposes the violation. Theorems~\ref{thm:small} and~\ref{thm:max} show that the resulting price ranges from a modest $0.104$ to arbitrarily close to $1$, and Corollary~\ref{cor:devices} shows that no quantum memory avoids it, already after a few uses. A related difference is known in the resource theory of coherence, where an operation can commute with dephasing although its Kraus operators do not~\cite{liu2017,chitambar2016}; here the outcome must be recorded because the uses share it, and our results say how large the price of recording can be.
\item \emph{The obstruction is the missing perfect average, not the missing inverse.} Block dephasing is irreversible and nevertheless behaves like a group symmetry (Remark~\ref{rem:block}). Whether a proposed symmetry beyond groups is compatible with sharing can therefore be decided by asking whether its symmetric channels are the fixed points of a perfect average. For full dephasing they are not, from dimension 3 on, and Theorem~\ref{thm:average} measures by how much.
\item \emph{The price is paid in coherence.} Everything that is lost in the separation lies in coherences of the output, which a covariant network with diagonal readout ignores (Proposition~\ref{prop:classical}). For such networks the separation is harmless, but such networks are also essentially classical. As soon as the output coherence is used, by measuring in another basis or by further processing that is not covariant, the price becomes real. Sharing a weight is one of the few ways in which a network of covariant layers can become sensitive to coherence (Example~\ref{ex:shared}), and it is precisely the joint symmetry condition that excludes it.
\end{enumerate}

For the design of quantum learning models, these points suggest a simple guideline. If the symmetry is a group, weights can be shared and the symmetry enforced without hesitation. If the symmetry is irreversible, one should first check whether a perfect average exists; if it does not, one has to decide whether the symmetry is required of each layer or of the whole network, because the two requirements lead to very different costs.

\subsection{Limitations}

\begin{itemize}
\item The separation concerns a joint condition (Section~\ref{sec:symmetric}). Under the weaker condition that each use on its own is covariant there is none, and under covariance of the whole device we do not know the limit.
\item Errors are averaged over uses, weights and inputs through Choi states. For $V_p$ the error lies entirely in coherences of the output (Section~\ref{sec:read}). A weight that is promised to be one of several commuting states is classical and can be shared freely.
\item Only dephasing is treated. Theorem~\ref{thm:symdevices} holds for every linear condition on Choi matrices with the same proof, but Theorems~\ref{thm:average} and~\ref{thm:max} are specific to dephasing.
\item We do not show that quantum weights or irreversible symmetries improve learning. Proposition~\ref{prop:classical} points in the opposite direction in the simplest case.
\end{itemize}

\subsection{Open questions and future work}

The results leave several questions open. Some concern the sharpness of our bounds, others the scope of the separation and its relevance for learning.
\begin{itemize}
\item \emph{How fast does $e_n$ converge to $\Delta$?} Theorem~\ref{thm:sharing} gives a gap of order $n^{-1/2}$, while in Example~\ref{ex:swap} the gap is $\Delta/n$, the rate of optimal cloning. If the faster rate holds in general, a quantum weight keeps its advantage over its classical description for considerably fewer uses than our bound allows, and the number of uses for which a quantum weight is worth keeping could be estimated from $\Delta$ alone.
\item \emph{Can the rate in Corollary~\ref{cor:devices} be improved to $n^{-1}$?} The upper bound $\esym_n\le1-\frac1n$ does not exclude this. For the small layer of Theorem~\ref{thm:small} we only know $\esym_2\approx0.044$ against the limit $0.104$; solving the semidefinite programs for three or four uses would show how quickly the price of symmetry builds up in the smallest case.
\item \emph{What is the limit for devices that are covariant as a whole?} Under this weaker condition the error of the layer of Theorem~\ref{thm:small} drops from $0.044$ to $0.017$ for two uses, but it remains positive. Our proof does not apply, because measuring the other uses need not leave covariant conditional channels. A positive limit would show that the separation does not depend on the strong form of the symmetry condition; a vanishing limit would show that the joint condition is essential.
\item \emph{What is the best average that may change populations?} Remark~\ref{rem:averages} shows that such averages can keep more coherence than $\frac1{d-1}$, for example $\frac35$ for $d_A=3$ and $d_B=2$. The optimal value is unknown. A better average of this kind would not directly improve Theorem~\ref{thm:price}(b), whose proof uses that populations are kept, so the question is also whether another construction can exploit it.
\item \emph{How large can $\DD$ be when $\Delta=0$, for given dimensions?} The smallest example reaches $0.104$ with $d_A=2$ and $d_B=3$, and the layers $V_p$ approach $1$ with an output of dimension $p^2$. It is open whether the register that stores the basis is necessary, and how fast the largest separation can grow with the dimension.
\item \emph{Which other irreversible symmetries are costly?} Theorem~\ref{thm:symdevices} holds for every linear condition on Choi matrices, but Theorems~\ref{thm:average} and~\ref{thm:max} are specific to dephasing. Remark~\ref{rem:block} suggests that the decisive property is whether the symmetric channels are the fixed points of a perfect average, which connects the question to the problem posed by Yoeli and Gour~\cite{yoeli2026} and to its partial solution by Ma and Zhang~\cite{ma2026}.
\item \emph{Can a shared weight make a network of covariant layers useful?} Example~\ref{ex:shared} shows that a shared weight can restore a sensitivity to coherence that covariant layers lose. Whether this effect can be exploited in a learning task, rather than in a constructed example, is open.
\end{itemize}

These questions suggest three directions for future work. The first is quantitative: sharper rates for $e_n$ and $\esym_n$, together with semidefinite programs for more than two uses, would show for how many uses a quantum weight remains useful and how early the price of symmetry appears in small layers. The second is structural: a general theory of symmetries without perfect averages, covering other resource destroying maps~\cite{liu2017} and covariance of a whole device, would tell which symmetries beyond groups are compatible with weight sharing, and would return to the algebraic description of weight sharing and equivariance in categorical deep learning~\cite{gavranovic2024} that motivated this work. The third concerns learning: small models trained on quantum data, in which shared weights and covariant layers can be compared directly, would test whether the effects described here matter in practice, including when the symmetry holds only approximately because of noise. Alongside these directions, the formal verification can be completed by including the exact value of Theorem~\ref{thm:max}, the construction of Appendix~\ref{app:upper} and compact groups.

\backmatter

\section*{Statements and Declarations}

\bmhead{Funding} No funding was received during this research.

\bmhead{Competing interests} The author has no relevant financial or non-financial interests to disclose.

\bmhead{Data availability} No experimental data were generated or analysed. The numbers in this paper are computed by the code described under Code availability.

\bmhead{Code availability} The Python library used for the computations, the example notebooks, the unit tests and the Lean files (Lean~4 and Mathlib, version 4.37.0), together with a list of the formally verified statements, are available at \url{https://github.com/ChuongQuoc1413017/quantum-weight-sharing}. The scripts for the figures and for the additional numerical checks of Section~\ref{sec:lean} are available from the author on request.

\bmhead{Author contributions} Q.C.N. conceived the study, carried out the analysis, checked the proofs and the formal verification, and wrote and approved the manuscript.

\bmhead{Use of AI tools} \emph{AI disclosure.} The starting question of this work, a quantum version of categorical deep learning that combines shared weights with symmetries beyond groups, is due to the author. Claude Opus 5.5 (developed by Anthropic) was used interactively to develop ideas and strategies for the theorem proofs, write the Lean formalization, prepare the figures, and improve the manuscript's overall presentation and readability. ChatGPT (developed by OpenAI, free version) was used as a reviewer for earlier versions. The results listed in Table~\ref{tab:lean} were checked by the Lean kernel, which does not depend on the AI tool.  The author reviewed these outputs and takes full responsibility for the content.

\begin{appendices}

\section{Proof of Theorem~\ref{thm:average}}\label{app:average}

\emph{Existence.} The matrix $E_A-\one$ has the eigenvalues $d_A-1$ and $-1$. So $M_\lambda$ in \eqref{eq:M} has the eigenvalues
\[
1+\lambda(d_A-1)(d_B-1),\quad1-\lambda(d_A-1),\quad1-\lambda(d_B-1),\quad1+\lambda ,
\]
and for $\lambda\ge0$ it is positive if and only if $\lambda\le\frac1{d-1}$. In this case entrywise multiplication with $M_\lambda$ is completely positive. Since the diagonal of $M_\lambda$ is 1 and the entries with $i\ne j$, $a=b$ are 0, it maps Choi matrices of channels to Choi matrices of channels. The result has no forbidden entries, populations are kept, and coherences are multiplied by $\lambda$. So it is an average with visibility $\lambda$.

\emph{Optimality.} Let $\Lambda$ be an average with visibility $\lambda$, regarded as a linear map on Choi matrices. Let $E_{uv}=\ketbra uv$ for $u=(i,a)$ and $v=(j,b)$. Complete positivity means that the matrix $\mathcal K_{(u,s),(v,t)}=\Lambda(E_{uv})_{st}$ is positive. We show that
\begin{equation}\label{eq:compress}
\Lambda(E_{uv})_{uv}=(M_\lambda)_{uv}\qquad\text{for all }u,v .
\end{equation}
Then $M_\lambda$ is a compression of $\mathcal K$, so it is positive and $\lambda\le\frac1{d-1}$.

If $H$ is Hermitian with $\Tr_BH=0$, then the Choi matrix of the fully depolarizing channel plus a small multiple of $H$ is the Choi matrix of a channel. The depolarizing channel is fixed by $\Lambda$. By linearity, $\Lambda(H)$ has no forbidden entries. If $H$ itself has no forbidden entries, then $\Lambda(H)$ is $H$ with its coherences multiplied by $\lambda$. By complex linearity we may use non-Hermitian combinations.
\begin{itemize}
\item \emph{Coherences} ($i\ne j$, $a\ne b$): $\Lambda(E_{uv})=\lambda E_{uv}$.
\item \emph{Equal inputs} ($i=j$, $a\ne b$): $\Lambda(E_{uv})$ has no forbidden entries, so its entry at $(u,v)$ is 0.
\item \emph{Populations} ($u=v$): the differences $E_{(i,a),(i,a)}-E_{(i,b),(i,b)}$ are fixed, so $w_i=\Lambda(E_{uu})-E_{uu}$ depends only on $i$. Each diagonal entry of $w_i$ is nonnegative, since we can choose $a$ such that $E_{uu}$ vanishes at this position. The channel that always outputs $a$ is fixed, so $\sum_iw_i=0$. Hence all diagonal entries of $w_i$ are 0, and $\Lambda(E_{uu})$ has the same diagonal as $E_{uu}$.
\item \emph{Equal outputs} ($i\ne j$, $a=b$): choose $c\ne a$. The matrix $\Lambda(E_{(i,a),(j,a)}-E_{(i,c),(j,c)})$ has no forbidden entries. So $\Lambda(E_{uv})_{uv}=\Lambda(E_{(i,c),(j,c)})_{uv}$, which is an entry of $\mathcal K$ in the row with index $\big((i,c),(i,a)\big)$. The diagonal entry of this row is $\Lambda(E_{(i,c),(i,c)})_{uu}=0$ by the previous point. A positive matrix with a zero on the diagonal has a zero row. So the entry is 0.
\end{itemize}
This proves \eqref{eq:compress}. \qed

\section{Optimal covariant parts for \texorpdfstring{$V_p$}{Vp}}\label{app:upper}

We show $\DD(V_p)\le1-\beta_p$. Let the indices $k_c$ attain the maximum in $\beta_p$, and let $\bar\psi$ be a unit eigenvector of $\sum_c\ketbra{u_{ck_c}}{u_{ck_c}}$ for the largest eigenvalue, so that $\frac1p\sum_c\abs{\braket{\bar u_{ck_c}}{\psi}}^2=\beta_p$. Let $N=\frac1p\sum_c\ketbra{t_{ck_c}}{t_{ck_c}}$. The average over $c$ removes the entries with $s\ne\tilde s$, so $N$ is the Choi state of a covariant channel. Since $\bra{t_{ck}}N\ket{t_{ck}}=\frac1p\delta_{k,k_c}$, we have $\Tr K(\ketbra\psi\psi\otimes N)=\beta_p$.

Now average $\ketbra\psi\psi\otimes N$ over the group generated by the following unitaries on $P'A'B$, in the notation $\ket x\ket i\ket{i',s}$:
\begin{align*}
&(i,i')\mapsto(i+1,i'+1),\qquad s\mapsto s+1,\qquad\text{the phases }\omega^{i-x}\text{ and }\omega^{s-x^2},\\
&(x,s)\mapsto(x+1,\,s+2i'+1).
\end{align*}
Each of them is a product of unitaries on $P'$, $A'$ and $B$ that permute basis vectors and multiply them with phases. So the average $\sigma$ is still a mixture of products with covariant parts. Its marginal on $P'A'$ is $\one/p^2$: the phases and shifts in the list act irreducibly on $P'$, and $N$ has the marginal $\one/p$ on $A'$. So $\sigma$ is the Choi state of a classical-weight layer with covariant parts.

On the subspace $i'=i$, which contains the supports of $\sigma$ and $K$, we use the coordinates $z=i-x$, $\kappa=s-x^2$ and $x$. The first four generators act only on $(z,\kappa)$, as shifts and phases in both coordinates. They generate an irreducible group there, so $\sigma=\frac1{p^2}\one\otimes\tau$ with a state $\tau$ on the factor $x$. The last generator maps $x\mapsto x+1$, $z\mapsto z-1$ and $\kappa\mapsto\kappa+2z$. It is a permutation of $(z,\kappa)$ times the cyclic shift of $x$. Hence $\tau$ commutes with the shift. By \eqref{eq:sectors}, $K=\one\otimes\ketbra\upsilon\upsilon$ with the uniform vector $\ket\upsilon=p^{-1/2}\sum_x\ket x$, which is an eigenvector of the shift. So $\tau=\beta_p\ketbra\upsilon\upsilon+\tau^\perp$ with $\tau^\perp\ge0$ and $\tau^\perp\ket\upsilon=0$, because all unitaries commute with $K$ and $\bra\upsilon\tau\ket\upsilon=\Tr K\sigma=\beta_p$. Together with $J_{V_p}=\frac1{p^2}\one\otimes\ketbra\upsilon\upsilon$ this gives
\[
\tfrac12\norm{J_{V_p}-\sigma}_1=\tfrac12\big((1-\beta_p)+\Tr\tau^\perp\big)=1-\beta_p .\tag*{\qed}
\]

\section{Proof of Corollary~\ref{cor:devices}}\label{app:finite}

The first statement holds because $\Delta(V_p)=0$ (Theorem~\ref{thm:sharing}). For the bound, fix a device that is symmetric at every use, with Choi state $\omega$ on $P'A'_1B_1\cdots A'_nB_n$, and use the notation of the proof of Theorem~\ref{thm:max}. The $p^2$ vectors $\ket{t_{ck}}$ are orthonormal. Measure each $A'_jB_j$ with the projectors onto them and the projector onto their orthogonal complement, and write $y=(c,k)$ for an outcome of the first kind. As in step 2 of the proof of Theorem~\ref{thm:sharing}, for a history $z$ of the first $j-1$ outcomes let $\tau^z$ be the state of $P'$ and $\omega^z$ the state of $P'A'_jB_j$, and let $\tau^{zy}$ be the state of $P'$ after outcome $y$ at use $j$, which has probability $q_{y|z}$.

The marginal $J_j$ is the average of $\omega^z$ over $z$. By \eqref{eq:K},
\[
\Tr K\omega^z=\sum_y\bra{\bar u_y}\!\otimes\!\bra{t_y}\,\omega^z\,\ket{\bar u_y}\!\otimes\!\ket{t_y}=\sum_yq_{y|z}\bra{\bar u_y}\tau^{zy}\ket{\bar u_y}.
\]
Replace $\tau^{zy}$ by $\tau^z$. This gives $\sum_yq_{y|z}\bra{\bar u_y}\tau^z\ket{\bar u_y}=\Tr K(\tau^z\otimes\omega^z_{A'_jB_j})$. As in the proof of Theorem~\ref{thm:symdevices}, $\omega^z_{A'_jB_j}$ is the Choi state of a covariant channel, so by step 2 of the proof of Theorem~\ref{thm:max} this is at most $\beta_p$. The largest eigenvalue of a traceless Hermitian operator $X$ on $\CC^p$ is at most $\sqrt{(p-1)/p}\,\norm X_2$. Hence
\[
\Tr K\omega^z\le\beta_p+\sqrt{\frac{p-1}p}\,\sum_yq_{y|z}\norm{\tau^{zy}-\tau^z}_2 .
\]
The bound \eqref{eq:energy} holds for every measurement, so by Jensen's inequality and the concavity of the square root
\[
\frac1n\sum_{j=1}^n\Tr KJ_j\le\beta_p+\sqrt{\frac{p-1}p}\sqrt{\frac1n\Big(1-\frac1p\Big)}=\beta_p+\frac{1-1/p}{\sqrt n}.
\]
Since $0\le K\le\one$ and $\Tr KJ_{V_p}=1$, the average error is at least $\frac1n\sum_j\Tr K(J_{V_p}-J_j)$, which gives the claim. \qed

\end{appendices}

\bibliography{references}

\end{document}